\documentclass[%
 reprint,
superscriptaddress,
 amsmath,amssymb,
 aps,
 nolongbibliography,
 pra
]{revtex4-2}

\usepackage{graphicx}% Include figure files
\usepackage{dcolumn}% Align table columns on decimal point
\usepackage{bm}% bold math
\usepackage{hyperref}% add hypertext capabilities
\hypersetup{
	colorlinks   = true, %Colours links instead of ugly boxes
	urlcolor     = blue, %Colour for external hyperlinks
	linkcolor    = blue, %Colour of internal links
	citecolor    = blue %Colour of citations
}

\usepackage{esint}
\usepackage{amsfonts}
\usepackage{gensymb}
\usepackage{siunitx}
\usepackage{verbatim}
\usepackage{graphicx}
\usepackage{textcomp}
\usepackage{times}
\usepackage{subcaption}
\usepackage{ragged2e}
\DeclareCaptionJustification{justified}{\justifying}
\usepackage{xcolor,colortbl}
\definecolor{LightCyan}{rgb}{0.88,1,1}
\definecolor{LightMagenta}{rgb}{1,0.88,1}
\newcolumntype{a}{>{\columncolor{LightCyan}}c}
\newcolumntype{b}{>{\columncolor{LightMagenta}}c}

\begin{document}

\title{Quantum magneto-electric effect: Applying Spin-1 Maxwell Hamiltonian to Viscous Topological Materials}

\author{Todd Van Mechelen}
\affiliation{Elmore Family School of Electrical and Computer Engineering, Birck Nanotechnology Center, Purdue University, West Lafayette, Indiana 47907, USA}

\author{Wenbo Sun}
\affiliation{Elmore Family School of Electrical and Computer Engineering, Birck Nanotechnology Center, Purdue University, West Lafayette, Indiana 47907, USA}

\author{Zubin Jacob}
\email{zjacob@purdue.edu}
\affiliation{Elmore Family School of Electrical and Computer Engineering, Birck Nanotechnology Center, Purdue University, West Lafayette, Indiana 47907, USA}

\begin{abstract}
Magneto-electric (ME) materials enable voltage control of magnetism and bianisotropic control of light, yet these functionalities generally rely on the local (long-wavelength) ME response $\eta(\omega,0)$. Recent works show that nonlocal electromagnetic (EM) response, such as momentum-dependent gyroelectric response originating from Hall viscosity, leads to topological electromagnetic phases in two dimensional (2D) materials, but only with broken time reversal symmetry. Here, we reveal that the spatially nonlocal ME response $\eta(\omega, \mathbf k)$ can give rise to a spin-1 time-reversal-invariant topological EM phase in 2D ME materials, which we refer to as the quantum magneto-electric effect (QMEE). Our theory leverages the Dirac-Maxwell correspondence and applies the spin-1 Maxwell Hamiltonians to uncover the topology of symmetry-enforced degenerate photonic bands in time-reversal-invariant ME materials, analogous to Kramers degenerate electronic bands. We show that the spatial dispersion (nonlocality) of the ME response, which we refer to as the ME viscosity in analogy to the Hall viscosity, introduces a momentum-dependent effective photon mass $m_{ph}(k)$ that opens a topological bandgap without lifting the bulk degeneracy. The degenerate photonic bands carry opposite Chern numbers $C_\pm=\pm2$, leading to non-trivial bulk topology characterized by the parity Chern number $C_p=2$. We further introduce the unique edge signature of this topological electromagnetic phase, a pair of massless helical spin-1 QMEE edge states that connect the bulk band gap and are protected against backscattering. Our results establish the QMEE as the time-reversal-invariant counterpart of the quantum gyroelectric effect and reveal nonlocality as a topological degree of freedom of ME materials, paving the way for robust ME devices.
\end{abstract}

\maketitle 

\section{Introduction}\label{sec:Intro}

Magneto-electric effects refer to the induction of material polarization by applied magnetic fields and material magnetization by applied electric fields~\cite{fert2024electrical,fiebig2005revival}. Magneto-electric couplings in materials enable voltage control of magnetism and new ways to tailor light-matter interactions~\cite{kezsmarki2014one,heron2014deterministic,spaldin2019advances,liang2021magnetoelectric}, leading to applications in optomechanics and spintronics, including ME switching~\cite{manipatruni2018voltage,heron2014deterministic,allibe2012room}, computing and memory devices~\cite{manipatruni2019scalable,hu2011high,kosub2017purely}, and spin-charge conversion in time-reversal invariant materials~\cite{sanchez2013spin}. These functionalities focus on the local ME response $\eta(\omega,0)$ in the long-wavelength limit ($k=0$). Recent works have pursued stronger ME couplings~\cite{spaldin2019advances,liang2021magnetoelectric} and nonlocal effects in ME response~\cite{malashevich2010band,rex2016nonlocal}. However, light-matter interactions exploiting the nonlocal behavior of momentum and frequency dispersive $\eta(\omega,\mathbf{k})$ remain much less explored.

Topological photonics enables light transport protected against backscattering from disorders, mostly in engineered structures such as photonic crystals and metamaterials~\cite{ozawa2019topological,jin2016topological,rechtsman2013photonic,hafezi2013imaging,lustig2022photonic,feng2026co,bahari2017nonreciprocal,cheng2025non,jin2025towards,shao2020high,liu2025photonic,cui2022photonic,zhirihin2026helical,ni2026topological,vakulenko2023adiabatic,khanikaev2013photonic,zhu2025topological,price2022roadmap,silveirinha2015chern}. Recent works revealed the role of nonlocality in material response for realizing topological electromagnetic (EM) phases in continuous media~\cite{van2018quantum,van2021optical,sun2023optical}, which paves the way for robust optoelectronics and information routing devices~\cite{sun2023optical}. Previous efforts largely focused on nonlocality in gyroelectric response in materials with broken time-reversal ($\mathcal{T}$) symmetry~\cite{van2021optical,van2018quantum,van2020viscous}. For example, in two-dimensional (2D) hydrodynamic electron systems, the Hall viscosity $\nu_H$~\cite{berdyugin2019measuring,souslov2019topological,hoyos2012hall} compactifies the originally unbounded momentum space of continuous media, leading to topological bulk plasmonic bands characterized by the optical N-invariant~\cite{van2021optical} and topologically protected unidirectional edge states, optical N-plasmons~\cite{sun2023optical}. However, these results inherently rely on external magnetic fields to open the bulk plasmonic band gap and thus necessarily break time-reversal symmetry~\cite{berdyugin2019measuring,souslov2019topological,hoyos2012hall}. Therefore, these topological phases and their protected edge states do not survive in $\mathcal{T}$-invariant materials, limiting their applications in $\mathcal{T}$-invariant systems.

\begin{figure}[!t]
\includegraphics[width= 3.4 in]{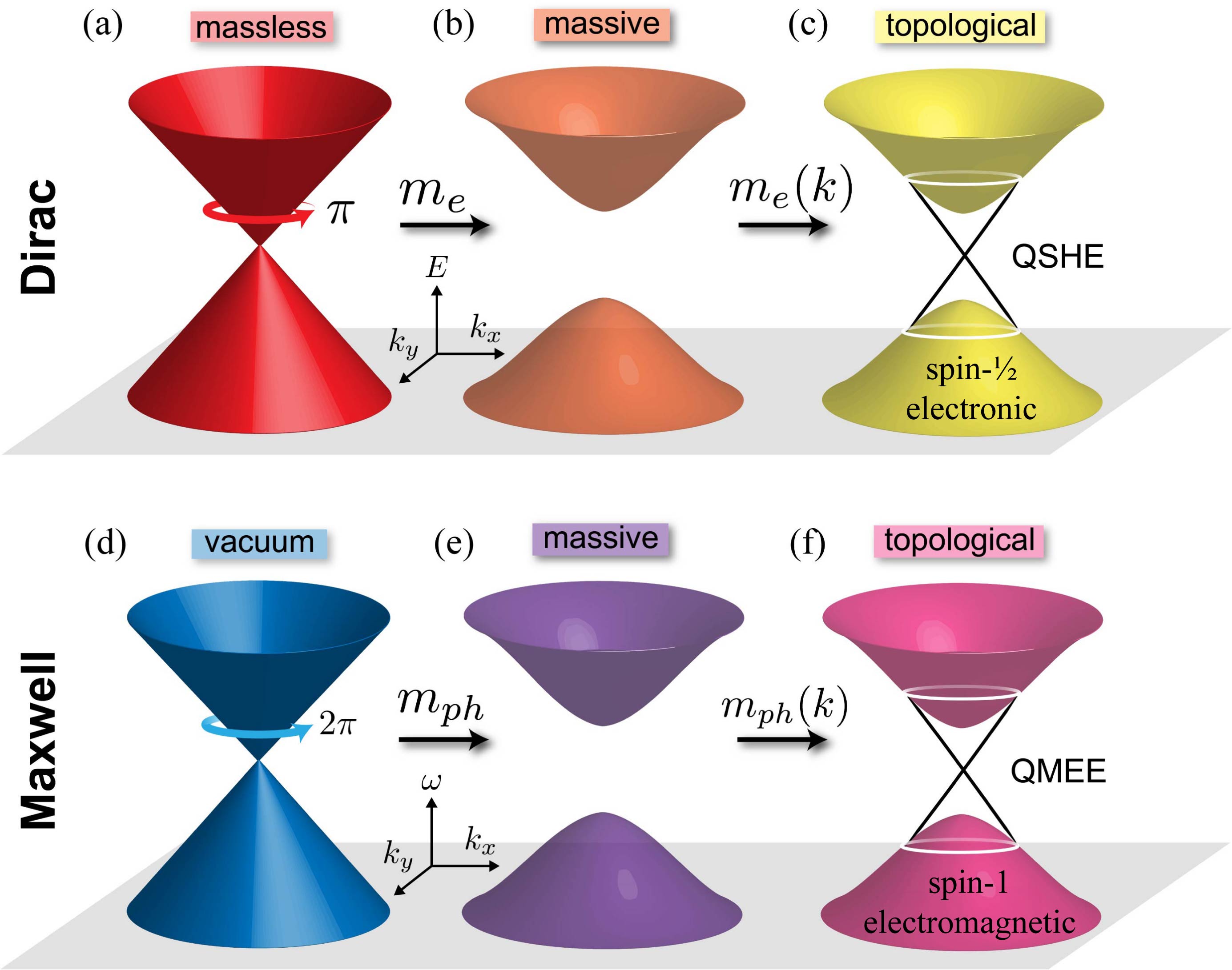}
\caption{(a-c) For electrons, a band gap is established at the zero energy point once mass $m_e$ is introduced. By including spatial dispersion in the mass $m_e=m_e(k)$, a time-reversal symmetric topological phase can emerge~\cite{shen2011topological}. The symmetry-protected edge states are spin-\textonehalf{} polarized, which is known as the quantum spin Hall effect (QSHE). (d-f) For photons, we predict that an equivalent band gap arises from the nonlocal magneto-electric viscosity contribution. This spin-1 topological electromagnetic phase is realized by opening a topological band gap with $k$-dependent effective photon mass $m_{ph}(k)$ due to magneto-electric viscosity. The symmetry-protected edge states (black lines) display spin-1 quantization in stark contrast to QSHE edge states and are dubbed the quantum magneto-electric effect (QMEE). They emerge from the transition region where $m_{ph}(k)=0$ changes sign (white ring).}
\label{fig:DiracPoint}
\end{figure}

In this Article, we reveal that the spatially nonlocal ME response can give rise to a time-reversal-invariant spin-1 topological EM phase in 2D materials, which we refer to as the quantum magneto-electric effect (QMEE). Our theory employs the Dirac-Maxwell correspondence and recently discovered symmetry-enforced degenerate spin-1 photonic pairs in ME materials, in analogy to electronic Kramers pairs. Previous works widely applied Schrodinger Hamitlonians and Dirac Hamiltonians to condensed matter systems for topological electronic properties~\cite{hasan2010colloquium,fu2007topological,bernevig2006quantum}, while the application of spin-1 Maxwell Hamiltonians to viscous materials remains relatively less explored. As shown in Fig.~\ref{fig:DiracPoint}, the Maxwell Hamiltonian in vacuum gives degenerate linear photonic bands similar to the massless electronic bands in Dirac Hamiltonians. Here, we show that the $\mathcal{T}$-invariant ME response contributes an effective photon mass $m_{ph}$ that opens a photonic band gap without lifting the spin-1 photonic pair degeneracy [Fig. 1(b, e)]. We further reveal that the spatial dispersion of the ME response, which we refer to as the ME viscosity in analogy to the Hall viscosity~\cite{hoyos2012hall}, introduces the momentum-dependency of photon mass $m_{ph}(k)$ and gives rise to non-trivial bulk topology [Fig.~\ref{fig:DiracPoint}(c, f)], in analogy to the momentum-dependent electron mass in the quantum spin Hall phase~\cite{bernevig2006quantum,shen2011topological}.

We uncover that our spin-1 topological EM phase in time-reversal-invariant ME materials carries degenerate photonic bands with opposite Chern numbers $C_\pm = \pm2$, giving rise to bulk topology characterized by the parity Chern number $C_p=2$. We further introduce the unique edge signature, a helical pair of spin-1 edge waves (QMEE edge states) that connect the bulk band gap and are protected against backscattering by the bulk topology. Our theory does not utilize pseudo spin-1/2 operators, different from previous works in photonic crystals constituted of bianisotropic media and gyroelectric media~\cite{khanikaev2013photonic,cui2022photonic}. Our results establish the QMEE as the $\mathcal{T}$-invariant counterpart of the quantum gyroelectric effects~\cite{van2018quantum}, and reveal nonlocality as a topological degree of freedom of ME materials, paving the way for robust ME devices.

\section{Spin-1 Maxwell Hamiltonians and Photonic Pairs}\label{sec:DiracMaxwell}
For completeness, we briefly review some key aspects of spin-1 Maxwell Hamiltonians and Dirac-Maxwell correspondence. In the Riemann-Silberstein (RS) basis~\cite{bialynicki2013role,barnett2014optical}, $\Psi_\pm = (\mathbf{E} \pm i\mathbf{H})/\sqrt{2}$, we can write Maxwell's equations in vacuum as,
\begin{equation}
\omega\Psi = \mathcal{H}^{0}_{\mathrm{ph}}\Psi, \qquad
\mathcal{H}^{0}_{\mathrm{ph}} = \sigma_z \otimes (\mathbf{k}\cdot\mathbf{S}),
\label{eq:H0}
\end{equation}
where $\Psi = (\Psi_+, \Psi_-)^{T}$, $\sigma_i$ are Pauli matrices acting on the two RS vectors, and $(S_i)_{jk} = -i\epsilon_{ijk}$ are spin-1 matrices acting on vector components of $\Psi_{\pm}$. The Dirac-Maxwell correspondence maps the massless Dirac Hamiltonian $\mathcal{H}^{0}_{e} = \sigma_z \otimes (\mathbf{k}\cdot\boldsymbol{\sigma})$ onto $\mathcal{H}^{0}_{\mathrm{ph}}$ by replacing the spin-1/2 Pauli matrices $\boldsymbol{\sigma}$ with the spin-1 matrices $\mathbf{S}$. As shown in Fig.~\ref{fig:DiracPoint}(a,d), this makes the two particles massless with linear dispersion, $\omega = \pm|\mathbf{k}|$, where we take $\hbar = c = 1$.

Meanwhile, photons and electrons carry different spins. Unlike electrons, whose time-reversal symmetry $\mathcal{T}_{e}^{2} = -1$ enforces Kramers degeneracy, photonic time reversal $\mathcal{T}_{\mathrm{ph}}^2 = 1$ does not enforce degeneracy by itself~\cite{silveirinha2017p,geva2025polarization}. In Ref.~\cite{spin1pair}, we find that spin-1 photons can recover the missing sign from the parity-time anti-commutativity, i.e., if a parity operator $\tilde{\mathcal{P}}_{\mathrm{ph}}$ anti-commutes with $\mathcal{T}_{\mathrm{ph}}$~\cite{spin1pair},
\begin{equation}
\begin{aligned}
\{\tilde{\mathcal{P}}_{\mathrm{ph}}, \mathcal{T}_{\mathrm{ph}}\} = 0, \qquad (\tilde{\mathcal{P}}\mathcal{T})_{\mathrm{ph}}^{2} = -1.
\end{aligned}
\label{eq:PT}
\end{equation}
As a result, $(\tilde{\mathcal{P}}\mathcal{T})_{\mathrm{ph}}$ preserves $\mathbf{k}$ and enforces the degeneracy of photonic bands at every momentum $\mathbf{k}$. The two partners $\psi_\mathbf{k}^+$ and $\psi_\mathbf{k}^-=-(\tilde{\mathcal{P}}\mathcal{T})_{\mathrm{ph}} \psi_\mathbf{k}^+$ at the same momentum $\mathbf{k}$ can be labeled by opposite parity labels $\pm 1$ through the inversion sewing relations, $\tilde{\mathcal{P}}_{\mathrm{ph}}\psi^{\pm}_{-\mathbf{k}} = \pm\psi^{\pm}_{\mathbf{k}}$, which also ensures orthogonality $\langle \psi_{\mathbf{k}}^{+}|\psi_{\mathbf{k}}^{-}\rangle =0$. We refer to the two degenerate partners at the same $\mathbf k$ as a spin-1 photonic pair~\cite{spin1pair}, which carry the bulk topological invariants discussed below. In the RS basis, since time reversal $\mathcal{T}_{ph} = \mathcal{K}$ is the complex conjugation, we can take $\tilde{\mathcal{P}}_{\mathrm{ph}} = \mathcal{D}_{\mathrm{ph}}\mathcal{P}_{\mathrm{ph}} = \sigma_y \otimes I_3$ as the product of spatial inversion $\mathcal{P}_{\mathrm{ph}} = -\sigma_x \otimes I_3$ and the duality transformation $\mathcal{D}_{\mathrm{ph}} = i\sigma_z \otimes I_3$~\cite{spin1pair}, and $I_3$ denotes the $3\times 3$ identity. 

We now reveal materials that can preserve this parity time anti-commutativity and spin-1 photonic pairs. For generic materials with permittivity $\varepsilon$, permeability $\mu$, and ME response $\eta$, we have $\mathbf{D} = \varepsilon\mathbf{E} + i\eta\mathbf{H}$ and $\mathbf{B} = -i\eta^{\dagger}\mathbf{E} + \mu\mathbf{H}$ and Maxwell Hamiltonians~\cite{spin1pair},
\begin{equation}
\begin{aligned}
\omega\mathcal{M}(\omega,\mathbf{k})\Psi &= \mathcal{H}^{0}_{\mathrm{ph}}(\mathbf{k})\Psi, \\
\mathcal{M} &= I_2 \otimes \alpha + \sigma_x \otimes \beta + \sigma_y \otimes \gamma + \sigma_z \otimes \xi,
\end{aligned}
\label{eq:M}
\end{equation}
where the response functions $\alpha = (\varepsilon + \mu)/2$, $\beta = (\varepsilon - \mu)/2$, $\gamma = (\eta - \eta^{\dagger})/(2i)$, and $\xi = (\eta + \eta^{\dagger})/2$. Since $\mathcal{H}^{0}_{\mathrm{ph}}$ already commutes with $(\tilde{\mathcal{P}}\mathcal{T})_{\mathrm{ph}}$, we find spin-1 photonic pairs persist in any medium whose response $\mathcal{M}$ also commutes with it. This restricts $\mathcal{M}$ to~\cite{spin1pair},
\begin{equation}
\alpha = \alpha^{T}, \quad \beta = \beta^{i}S_i, \quad \gamma = \gamma^{i}S_i, \quad \xi = \xi^{i}S_i,
\label{eq:allowed}
\end{equation}
where $\alpha$ and the coefficients $\beta^{i}$, $\gamma^{i}$, $\xi^{i}$ are real. i.e., $\mu = \varepsilon^*$ and $\eta$ is antisymmetric, $\eta^T = -\eta$. We note that the condition on $\varepsilon$ and $\mu$ relaxes to $\varepsilon \propto \mu$ in the normalized RS basis, $\Psi_\pm = (\sqrt{\varepsilon}\,\mathbf E \pm i\sqrt{\mu}\,\mathbf H)/\sqrt2$~\cite{spin1pair}, which we use in the following discussions.

\section{Spin-1 topological invariants in dispersive viscous magneto-electric media}\label{sec:TopologicalInsulators}

In this section, we apply the spin-1 photonic pairs to viscous ME media and reveal their topological properties. The distinguishing feature of our work is the robust definition of topological invariants in the presence of explicit temporal and spatial dispersion of materials, which is absent in photonic crystals and metamaterials~\cite{khanikaev2013photonic,chern2022photonic,he2025classification}. We reveal a spin-1 topological electromagnetic phase emerging from magneto-electric viscosity that fulfills the parity time anti-commutativity and opens a topological band gap, which is equivalent to the role of the electron mass in Dirac's equation, as illustrated in Fig.~\ref{fig:DiracPoint}. We demonstrate this explicitly using the Dirac-Maxwell correspondence, where the dynamics of the field are captured entirely by a $6\times 6$ dimensional Maxwell Hamiltonian $\mathcal{H}_{ME}$ inside viscous magneto-electric media with both momentum and frequency dispersion.

\subsection{Maxwell Hamiltonians in time-reversal-invariant magneto-electric media}
To this end, we consider a 2D ME medium with isotropic permittivity $\varepsilon$, permeability $\mu$, and antisymmetric ME response $\gamma = \gamma^z(\omega,\mathbf k)S_z$, which is compatible with Eq.~\eqref{eq:allowed} and preserves the degenerate spin-1 photonic pairs in Sec.~\ref{sec:DiracMaxwell}. We take the in-plane wave vector $\mathbf k = k_x\hat{\mathbf x} + k_y\hat{\mathbf y}$, and follow the convention $e^{i\mathbf k\cdot\mathbf r - i\omega t}$ in the normalized RS basis, $\Psi_\pm = (\sqrt{\varepsilon}\,\mathbf E \pm i\sqrt{\mu}\,\mathbf H)/\sqrt2$. The Maxwell Hamiltonian thus includes both the vacuum Hamiltonian and dispersive magneto-electric contributions. We have~\cite{spin1pair},
\begin{equation}\label{H_maxwell}
\mathcal{H}_{ME}\Psi = v[\mathcal{H}^{0}_{ph}-\sigma_y\otimes S_z(\omega\gamma^z)]\Psi = \omega\Psi
\end{equation}
where
\begin{equation}\label{eq:MassiveMaxwell}
\qquad \mathcal{H}_{ME}=v\begin{bmatrix}
k_xS_x+k_yS_y & i \omega\gamma^z S_z\\
-i \omega\gamma^z S_z & -(k_xS_x+k_yS_y)
\end{bmatrix},
\end{equation}
where $\sqrt{\varepsilon\mu}=v^{-1}$ is the speed of light in the media. We note that this antisymmetric ME response $\gamma$ follows Eq.~\eqref{eq:allowed}, so $\mathcal H_{\rm ME}$ commutes with $(\tilde{\mathcal P}\mathcal T)_{\rm ph}$ at every $\mathbf k$, $[(\tilde{\mathcal P}\mathcal T)_{\rm ph},\mathcal H_{\rm ME}(\mathbf k)]=0$. In addition, for $\gamma^z$ even in $\mathbf k$, it further preserves $\mathcal T_{\rm ph}$ and $\tilde{\mathcal P}_{\rm ph}$ separately, $\mathcal T_{\rm ph}\,\mathcal H_{\rm ME}(\mathbf k)\,\mathcal T_{\rm ph}^{-1}=\mathcal H_{\rm ME}(-\mathbf k), \tilde{\mathcal P}_{\rm ph}\,\mathcal H_{\rm ME}(\mathbf k)\,\tilde{\mathcal P}_{\rm ph}^{-1}=\mathcal H_{\rm ME}(-\mathbf k)$.

Comparing Eq.~\eqref{H_maxwell} with the similar massive Dirac Hamiltonian $\mathcal{H}_e=\mathcal{H}_e^0+\sigma_x\otimes \mathcal{I}_2(m_e)$, the time-invariant ME response gives rise to an effective photon mass~\cite{spin1pair},
\begin{equation}
m_{ph}(\omega,\mathbf{k})=-\omega\gamma^z(\omega,\textbf{k}),
\end{equation}
This effective photonic mass $m_{ph}$ enters Maxwell's equations similar to the electron mass $m_e$ of the Dirac equation,
\begin{equation}\label{bulkdisp}
\omega=v\sqrt{k^2+m_{ph}^2}, \qquad E_e=\sqrt{k^2+m_e^2}.
\end{equation}
where $m_e(k)$ is the electron mass that can also have k dependence~\cite{shen2011topological,Bernevig1757}. Since the mass term commutes with $(\tilde{\mathcal P}\mathcal T)_{\rm ph}$, $m_{\rm ph}$ opens a band gap without lifting the degeneracy, and every band remains a spin-1 photonic pair at every $\mathbf k$. Therefore, $m_{ph}$ mimics the spin-orbit interaction in graphene \cite{Kane2005} and modifies the transversality condition to $i\mathbf{k}\cdot\pmb{\Psi}_\pm=m_{ph}\hat{\mathbf{z}}\cdot\pmb{\Psi}_{\mp}$. This adds a longitudinal component to the propagating fields, which is not present in conventional photonic media [Fig.~\ref{fig:fig3}(c,d)].

We now utilize the opposite parity label states with photon wave functions $\Psi$ represented by $\psi^\pm_\mathbf{k}$ (spin-1 photonic pairs) to define the bulk electromagnetic waves. We find~\cite{spin1pair},
\begin{subequations}\label{eq:ParityStates}
\begin{align}
&\begin{aligned}
    \psi_\mathbf{k}^+=\frac{1}{2}\begin{bmatrix}
    -(k\hat{\mathbf{z}}+m_{ph}\hat{\mathbf{k}})/q+i\hat{\pmb{\varphi}}\\
    -i(k\hat{\mathbf{z}}-m_{ph}\hat{\mathbf{k}})/q+\hat{\pmb{\varphi}}
\end{bmatrix},
\end{aligned}\\
&\begin{aligned}
     \psi_\mathbf{k}^-=\frac{1}{2}\begin{bmatrix}
    -(k\hat{\mathbf{z}}-m_{ph}\hat{\mathbf{k}})/q+i\hat{\pmb{\varphi}}\\
    i(k\hat{\mathbf{z}}+m_{ph}\hat{\mathbf{k}})/q-\hat{\pmb{\varphi}}
\end{bmatrix},
\end{aligned}
\end{align}
\end{subequations}
where $q=\sqrt{m_{ph}^2+k^2}$, $\hat{\pmb{\varphi}}$ is the cylindrical unit vector of $\mathbf{k}$. These two states form the orthogonal spin-1 photonic pair at each $\mathbf k$. In addition, since $\mathcal T_{\rm ph}$ and $\tilde{\mathcal P}_{\rm ph}$ are symmetries separately, they are also time-reversal partners at opposite momenta, $\psi^\pm_{\mathbf k}=\mathcal T_{\rm ph}\psi^\mp_{-\mathbf k}$, with opposite parity labels, $\tilde{\mathcal P}_{\rm ph}\psi^\pm_{-\mathbf k}=\pm\psi^\pm_{\mathbf k}$. 

\subsection{Spin-1 Topological Invariants}

In analogy to the electronic QSHE, the topology of the photonic bands is decided by the effective photon mass dependence on frequency and momentum. Here, temporal and spatial dispersion of the EM response and effective photon mass emerge naturally from antiparticle and time-reversal symmetry respectively, which are fundamental to the definition of our QMEE. Time-reversal symmetry requires the antisymmetric ME response to be even in momentum, $\gamma^z(\omega,\mathbf k) = \gamma^z(\omega,-\mathbf k)$, and the reality of the electromagnetic fields then requires it to be odd in frequency, $\gamma^z(\omega,\mathbf k) = -\gamma^z(-\omega,\mathbf k)$. The photon mass $m_{\rm ph} = -\omega\gamma^z$ is therefore even in both $\omega$ and $\mathbf k$. For demonstration, we take $\gamma^z(\omega,\mathbf{k})=-m_{ph}(\mathbf{k})/\omega$ which fulfills all the necessary constraints. % and conveniently removes any frequency dispersion in the effective mass $\partial_\omega m_{ph}=0$. 
From the definition of the spin-1 photonic pairs $\psi^\pm_\mathbf{k}$ [Eq.~(\ref{eq:ParityStates})], we find the (skyrmion) winding number $N$,
\begin{subequations}
\begin{equation}\label{wind_N}
    N=\frac{1}{4\pi}\int d^2k F_{xy}=\frac{1}{4\pi}\int d^2k~\hat{\mathbf{d}}\cdot(\partial_x\hat{\mathbf{d}}\times\partial_y\hat{\mathbf{d}}),
\end{equation}
\begin{equation}
    C_\pm=\pm 2N,
\end{equation}
\end{subequations}
where $\mathbf{d}=k_x\hat{\mathbf{x}}+k_y\hat{\mathbf{y}}+m_{ph}\hat{\mathbf{z}}$, and $\hat{\mathbf d}=\mathbf d/|\mathbf d|$. The winding number $N$ counts how many times $\hat{\mathbf d}$ wraps the unit sphere as $\mathbf k$ covers the momentum plane.

\begin{figure}[!t]
\includegraphics[width= 3 in]{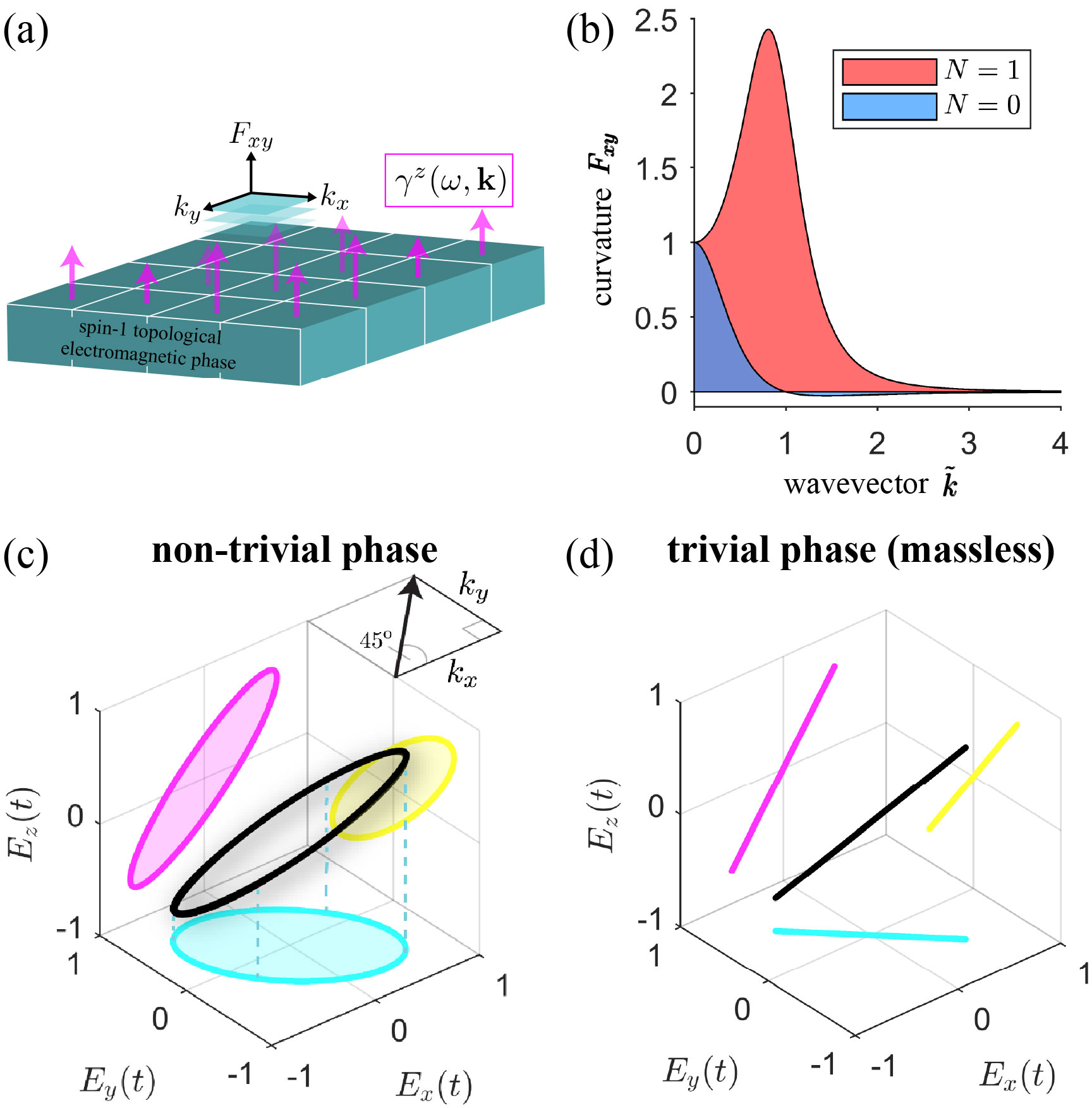}
\caption{Example of a trivial and non-trivial $\mathcal{T}$-invariant topological electromagnetic phase. As a demonstration, we take the effective photon mass to be $m_{ph}(\mathbf{k})=a-bk^2$. $ab=-1$ represents the trivial case and $ab=1$ represents the non-trivial case. $N=[\mathrm{sgn}(a)+\mathrm{sgn}(b)]/2$ labels the skyrmion number. (a) Berry flux through the $k_x$-$k_y$ surface, where $\tilde{k}= k/a$ and $a>0$. (b) Berry curvature for a photonic skyrmion. (c) Real electric field polarization $\mathbf{E}(t)$ of a plane wave at $\tilde{k}_x=\tilde{k}_y=1/2$ for the non-trivial phase. The electric field for the bulk $\psi^+_\mathbf{k}$ state is generally described by a 3D polarization (black line) in the non-trivial phase, as opposed to the polarization in the trivial phase. The magenta, cyan, and yellow lines show the elliptical projections of this 3D polarization in each of the orthogonal planes. (d) The equivalent polarization with zero effective mass $m_{ph}=0$.}
\label{fig:fig3}
\end{figure}

For the topological electromagnetic phase, each skyrmion independently breaks time-reversal symmetry but combines to preserve $\mathcal{T}$, resulting in a vanishing total Chern number $C=C_+ +C_-=0$. Nevertheless, the parity Chern number $C_p=(C_+-C_-)/2$ is non-zero and quantized to an even integer $C_p=2N\in 2\mathbb{Z}$, which is fundamentally tied to the spin-1 algebra of the photon. This can be understood by considering that when $\hat{\mathbf d}$ wraps the unit sphere once, a spin-1/2 Dirac electron collects a Berry flux of $2\pi$ and a Chern number of $\pm 1$~\cite{prodan2009robustness}, whereas a spin-1 photon collects a Berry flux of $4\pi$ and a Chern number of $\pm 2$. Hence, a distinct spin-1 topological electromagnetic phase exists in the viscous magneto-electric media when $N\neq 0$ and essentially describes two superimposed bosonic Chern insulators. We note that the infinite integral poses no difficulty for us, as the ME viscosity regularizes the ME response at large momentum. 

The photon mass $m_{ph}$ deserves a bit more discussions. We have implicitly assumed the mass $\partial_\omega (\omega\gamma^z)=-\partial_\omega m_{ph}=0$ is frequency independent, but this is not necessary for our theory. Since $\gamma^z$ is odd, an oscillator term~\cite{tretyakov2007bianisotropic} in ME response is generally given as,
\begin{align}
\begin{aligned}
    -\omega \gamma^z=m_{ph}=\frac{\omega^2 }{\omega^2-\omega_0^2}m_0,
    \partial_\omega \\m_{ph}=-2\omega\frac{\omega_0^2}{(\omega^2-\omega_0^2)^2}m_0.
\end{aligned}
\end{align}
Clearly $\partial_\omega m_{ph} = 0$ is ideal when $\omega_0=0$. Nevertheless, even when the oscillator is off resonance $\omega_0/\omega \ll 1$ the mass approaches a constant $\lim_{\omega\to\infty} m_{ph}\neq 0$. For demonstrative purposes, we take $\partial_\omega m_{ph} = 0$ and ignore any frequency dependence in the mass. We note that this simple procedure keeps fundamental properties of response functions, such as positive definiteness and causality.

For concreteness, in the following, we take a specific spatially dispersive form of the effective photon mass arising solely from nonlocal magneto-electricity
\begin{equation}\label{example_photonmass}
m_{ph}=-\omega\gamma^z(\omega,\textbf{k})=a-b(k_x^2+k_y^2),
\end{equation}
where $b$ represents the quadratic $k$-dependence. We refer to this term as the magneto-electric viscosity, in analogy to the role of Hall viscosity in gyroelectric material~\cite{hoyos2012hall}, which leads to a second-order momentum dependence in the gyroelectric response (Hall conductivity)~\cite{hoyos2012hall}.

From Eq.~(\ref{wind_N}), we find the Berry curvature for the effective photon mass in Eq.~(\ref{example_photonmass}) is
\begin{subequations}\label{eq:ContinuousSkyrmion_main}
\begin{equation}
    F_{xy}=\frac{a+bk^2}{[k^2+(a-bk^2)^2]^{3/2}},
\end{equation}
\begin{equation}
    N=\frac{1}{4\pi}\int d^2 k F_{xy}=\frac{1}{2}[\mathrm{sgn}(a)+\mathrm{sgn}(b)],
\end{equation}
\end{subequations}
where $\mathrm{sgn}(a) = \mathrm{sgn}(b)$ gives the spin-1 topological EM phase with parity Chern number $C_p = \pm 2$, and $\mathrm{sgn}(a) = - \mathrm{sgn}(b)$ represents the trivial phase. In Fig.~\ref{fig:fig3}, we plot the distributions of Berry flux (Fig.~\ref{fig:fig3}(a)) and Berry curvature (Fig.~\ref{fig:fig3}(b)) for the two phases. In the non-trivial phase, the Berry curvature keeps the same sign at all momenta and is concentrated around the ring where $m_ph(k)$ inverses sign. In the trivial phase, it changes sign at $k = \sqrt{|a/b|}$, and its integral cancels exactly. In addition, as shown in Fig.~\ref{fig:fig3}(c,d), we reveal the differences in electric field polarization of bulk waves for the topological phase and the trivial $m_{ph}=0$ case.

\begin{figure}[!t]
\includegraphics[width= 2 in]{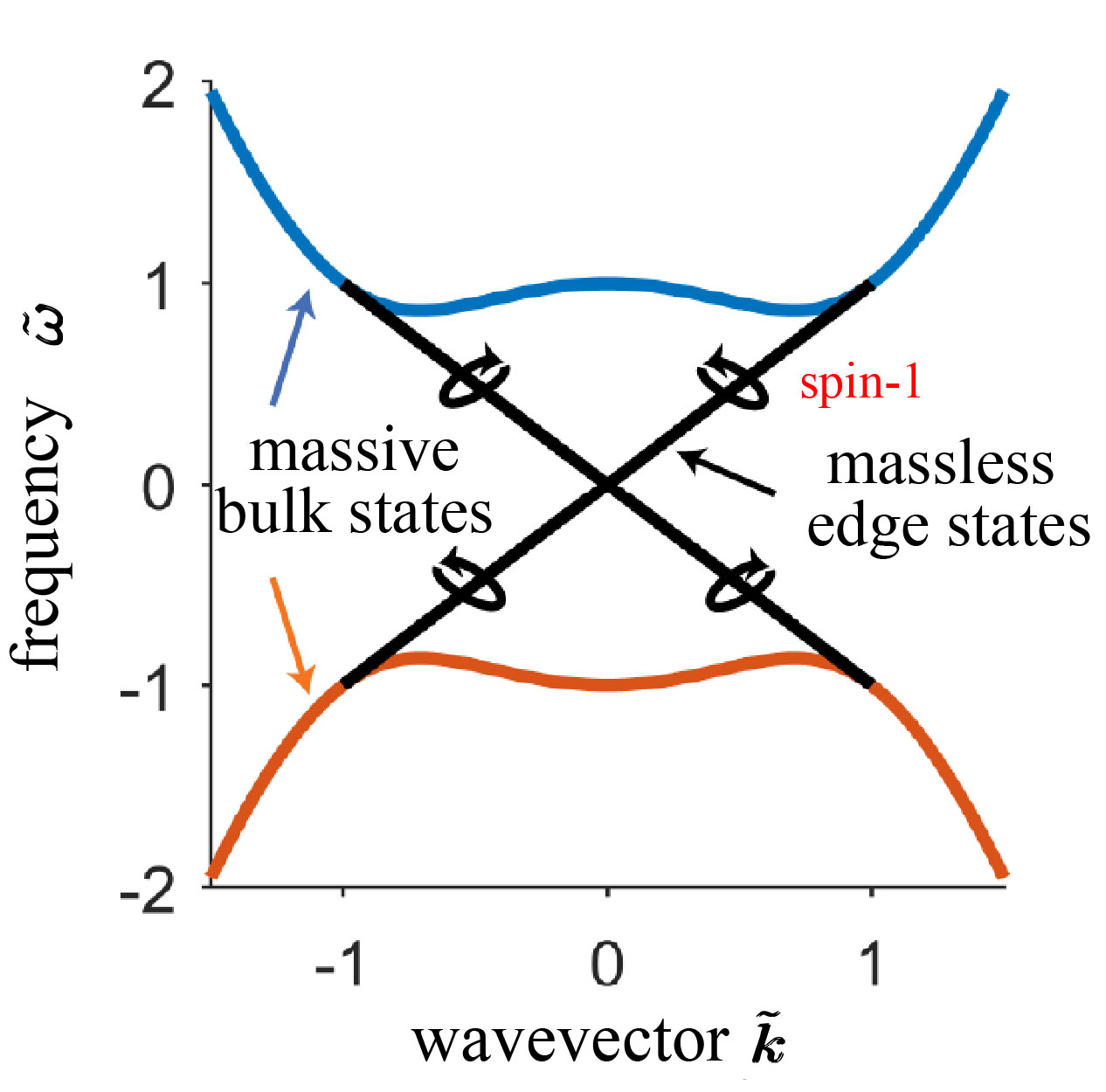}
\caption{The dispersion of bulk states (orange and blue) and QMEE edge states (black) for the non-trivial phase with $ab=1$. The edge states touch the bulk bands at $m_{ph} = 0$. The non-trivial topological phase consists of massive bulk states and massless edge states. $\tilde{k}= k/a$ and $\tilde\omega=\omega/(v a)$}
\label{fig:fig4}
\end{figure}

\section{Quantum magneto-electric effect (QMEE)}\label{sec:QSHE}

\begin{figure}[!t]
\includegraphics[width= 3.4 in]{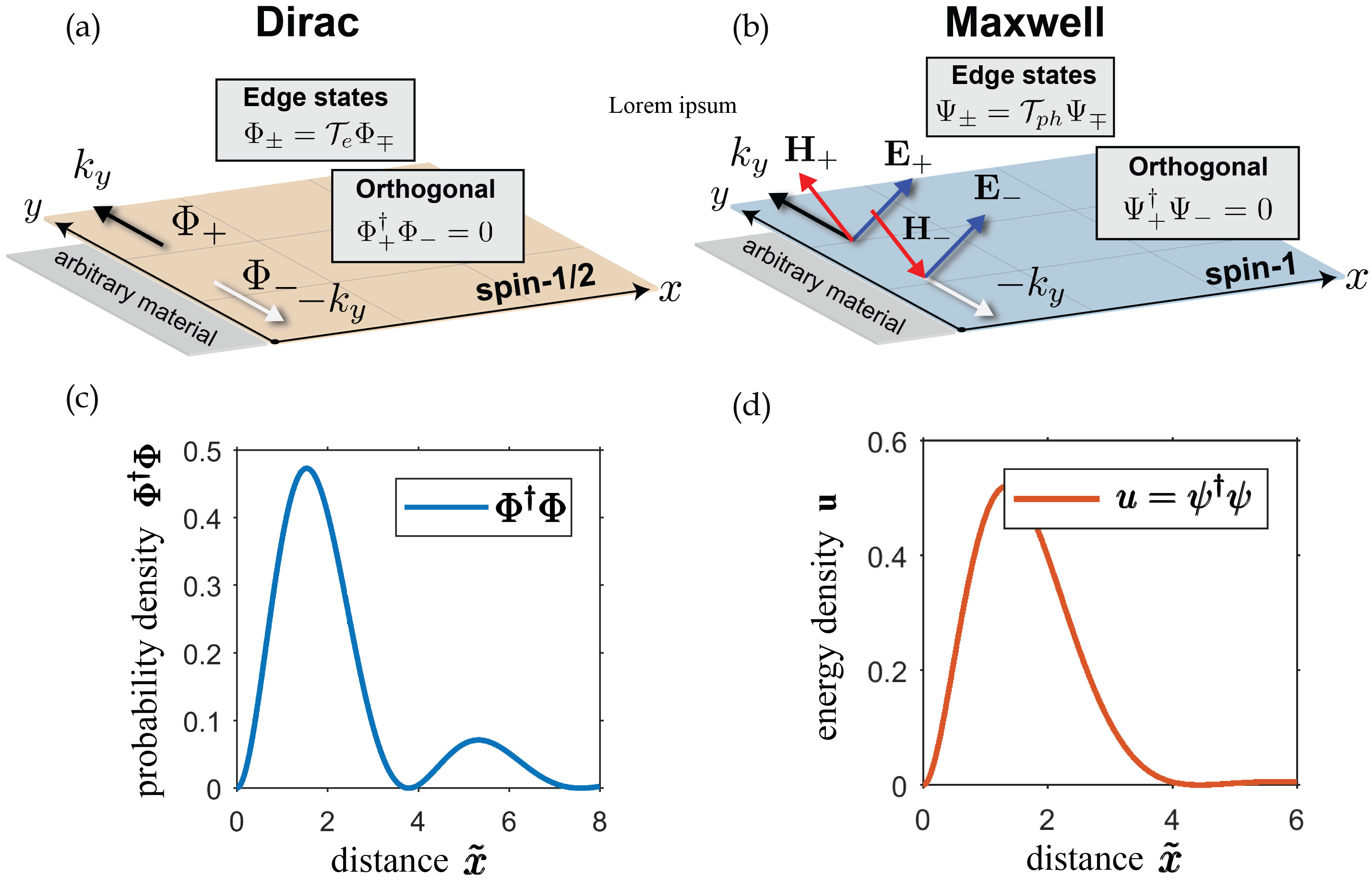}
\caption{(a) QSHE states of the spin-\textonehalf{} topological electronic phases. The counter-propagating edge states are orthogonal Kramers pairs and are robust to back-scattering. Moreover, the electronic wavefunction vanishes at the edge $\Phi_{\rm QSHE}^\pm(x=0^+)=0$, making them insensitive to boundary defects. (b) Analogous QMEE states of the topological electromagnetic phase. All components of the electromagnetic field vanish at the boundary $\psi_{\rm QMEE}^\pm(x=0^+)=0$, which is only possible due to the presence of spatial dispersion. (c) The probability density of the electronic edge states. (d) The energy density of the photonic edge states, where $\tilde{x}=ax$ and we take $ab=1$, $\tilde{k}_y=1/2$. Notice that the wave function is identically zero outside the medium for both (c) and (d).}
\label{fig:EdgeStates}
\end{figure}

In this section, we introduce the unique edge signature of the spin-1 topological electromagnetic phase (Fig.~\ref{fig:EdgeStates}), the QMEE edge states, which have no counterpart in traditional surface photonics~\cite{Takayama2008}. These QMEE edge states are localized entirely within the viscous magneto-electric material $\psi_{\rm QMEE}(x>0)$ and propagate along the edges with intriguing open boundary conditions. Physically, the topological nature of the medium ensures all components of the electromagnetic field vanish at the edge $\psi_{\rm QMEE}(x=0^+)=0$ such that the contacting medium at $x=0$ can be completely arbitrary (Fig.~\ref{fig:EdgeStates}). We note that identical open boundary conditions are employed in topological electronics, with examples ranging from the SSH model to the graphene spin Hall phase \cite{Delplace2011,shen2011topological}. The existence of the QMEE edge states is thus guaranteed by bulk topology and bulk-edge correspondence~\cite{tauber2020anomalous,hassani2020physical,fu2021topological}, and their dispersion and mode profiles are immune to boundary effects.

We now consider a semi-infinite ME medium in the non-trivial phase ($C_p = \pm2$) that occupies $x > 0$ and an arbitrary medium in $x \le 0$. Since the edge states are an inherent property of the bulk topology, we look for solutions that do not rely on any particular interface condition, i.e., we impose the open boundary condition $\psi_{\rm QMEE}(x = 0^+) = 0$ (not the conventional additional boundary condition of spatially dispersive media \cite{agranovich2013crystal}). For localized states, the fields further decay into the bulk viscous ME media $\psi_{\rm QMEE}(x \to \infty) = 0$. To solve this QMEE edge states, we take $k_{x}\to i\kappa$ with $\mathrm{Re}\,\kappa>0$ along the decay direction and keep $k_{y}$ along the propagating edge, $\psi_{\rm QMEE}^\pm=\psi_{\rm QMEE}^\pm (x)e^{ik_y y-i\omega t}$. Substituting $k_{x}\to i\kappa$ into the bulk dispersion in Eq.~\eqref{bulkdisp}, we obtain the characteristic equation of the decay constant $\kappa$,
\begin{equation}\label{edge_char}
    \frac{\omega^{2}}{v^{2}}=k_{y}^{2}-\kappa^{2}+\left[a-b\left(k_{y}^{2}-\kappa^{2}\right)\right]^{2},
\end{equation}
which is quadratic in $\kappa^2$. For $\omega$ and $k_y$ inside the band gap, it has two solutions $\kappa_{1,2}$ due to the ME viscosity. We see that two counter-propagating edge state solutions can therefore be written as the linear superposition of two evanescent waves, $\psi_{\rm QMEE}(x) = c_1\,e^{-\kappa_1 x} + c_2\,e^{-\kappa_2 x}$. Applying the open boundary conditions, we find, 
\begin{subequations}\label{eq:QSHEEdgeState}
\begin{equation}
\psi_{\rm QMEE}^\pm (x>0)=\frac{\psi^{\rm QMEE}_0}{\sqrt{2}}\begin{bmatrix}
-\mathrm{sgn}(b)\mathbf{e}_\pm \\
\pm i\mathbf{e}_\mp
\end{bmatrix}(e^{-\kappa_1 x}-e^{-\kappa_2 x}),
\end{equation}
\begin{equation}
\kappa_{1,2} =\frac{1}{2|b|}\left[1\pm\sqrt{1+4b(bk_y^2-a)}\right],
\end{equation}
\begin{equation}
    \omega_{\pm}=\pm vk_y, \qquad -\sqrt{\frac{a}{b}} <  k_y < \sqrt{\frac{a}{b}}, 
\end{equation}
\end{subequations}
where $\mathbf{e}_\pm=(\pm i\hat{\mathbf{x}}+\hat{\mathbf{z}})/\sqrt{2}$ are the usual spin-1 helical eigenstates of the massless vacuum. Equation~\eqref{eq:QSHEEdgeState} shows that the QMEE edge states exist only in the topological phase with $\mathrm{sgn}(a)=\mathrm{sgn}(b)$, which confirms the edge state as an inherent property of the topological photonic band structure. 

We note that the edge states are also orthogonal spin-1 time-reversal partners at opposite $\mathbf k$, $\psi_{\rm QMEE}^\pm= \mathcal{T}_{ph}\psi_{\rm QMEE}^\mp$, $\psi_{\rm QMEE}^{\pm,\dagger} \psi_{\rm QMEE}^\mp=0$, and therefore robust against backscattering~\cite{wang2009observation,gao2016probing}. Meanwhile, unlike the bulk partners, they are not degenerate at a given $\mathbf k$, since the edge breaks the inversion contained in $(\tilde{\mathcal P}\mathcal T)_{\rm ph}$. Moreover, the states are linearly dispersive $\partial_\mathbf{k}\omega=v\hat{\mathbf{k}}$ and purely transverse polarized $\mathbf{k}\cdot\mathbf{e}_\pm=0$, which are fundamentally distinct from conventional surface electromagnetic states that possess longitudinal fields~\cite{li2022spin,bliokh2012transverse}. 

In Fig.~\ref{fig:fig4}, we present the dispersion of the QMEE edge states together with the bulk bands. Here, each bulk band is a doubly degenerate spin-1 photonic pair, whereas each edge branch is a single state. The bulk states are massive, with the band gap opened by $m_{\rm ph}$, whereas the edge states are massless and disperse linearly at the speed of light $v$ in the medium. The two edge states propagate in opposite directions, close the bulk band gap, and connect the positive- and negative-frequency bulk bands. They join exactly at $k_{y}=\pm\sqrt{a/b}$, where the photon mass $m_{\rm ph}$ passes through zero. This gap closing dispersion reveals the topological nature of the QMEE edge states.

In Fig.~\ref{fig:EdgeStates}(b,d), we present the polarization and the energy density of the QMEE edge states. The QMEE edge state energy density $u_{\pm}\propto|e^{-\kappa_{1}x}-e^{-\kappa_{2}x}|^{2}$ vanishes at the edge and reaches its maximum inside the ME medium. We note that this edge profile originates from nonlocality, as the ME viscosity provides two $\kappa$ solutions that cancels the fields at the edge and controls the confinement through $\kappa_{1}+\kappa_{2}=1/|b|$. 

\begin{table*}[!t]
\setlength\arrayrulewidth{1.5pt}
\centering
\caption{Dirac-Maxwell correspondence for the spin-1 $\mathcal{T}$-invariant topological electromagnetic phase.}
\label{tab:DiracMaxwell}
\begin{tabular}{|c|a|b|}
\hline
\textbf{Property} & \textbf{Dirac} (electron) & \textbf{Maxwell} (photon) \\ \hline
2D Hamiltonian, $H$ & $\begin{aligned} H_e &= v\sigma_z\otimes(k_x\sigma_x+k_y\sigma_y)\\ &+ \sigma_x\otimes 1_2(m_e)\end{aligned}$ & $ \begin{aligned} \mathcal{H}_{ph} &= v\sigma_z\otimes(k_xS_x+k_yS_y)\\ &+ \sigma_y\otimes S_z(m_{ph} v)\end{aligned}$ \\ \hline

Dispersion relation, $\omega$ & $E=\sqrt{v^2 k^2+m_e^2}$ & $\omega=v\sqrt{k^2+m_{ph}^2}$ \\ \hline
Time-reversal operator, $\mathcal{T}$ & $\begin{aligned}\mathcal{T}_e &= 1_2\otimes\sigma_y\mathcal{K} \\ \mathcal{T}_e^2 &= -1\end{aligned}$ & $\begin{aligned}\mathcal{T}_{ph} &= \mathcal{K} \\ \mathcal{T}_{ph}^2 &= +1\end{aligned}$\\ \hline
Parity operator, $\mathcal{P}$  & $\begin{aligned}\mathcal{P}_e &= \sigma_x\otimes 1_2 \\ \mathcal{P}_e^2 &= +1\end{aligned}$ & $\begin{aligned}\tilde{\mathcal{P}}_{ph} &= \sigma_y\otimes 1_3 \\ \tilde{\mathcal{P}}_{ph}^2 &= +1\end{aligned}$\\ \hline
Commutator & $[\mathcal{P}_e,\mathcal{T}_e]=0$ & $\{\tilde{\mathcal{P}}_{ph},\mathcal{T}_{ph}\}=0$ \\ \hline
Parity-time operator, $\mathcal{PT}$ & $(\mathcal{PT})_e^{2}=-1$ & $(\tilde{\mathcal{P}}\mathcal{T})_{ph}^{2}=-1$ \\ \hline
Spin, $s$ & $s=1/2$ & $s=1$ \\ \hline
Monopole strength, $Q_s$ & $Q_{1/2}=s=1/2$ & $Q_{1}=s=1$ \\ \hline
Time-reversal invariant & $\mathbb{Z}_2$: $\{0,1\}$ & $2\mathbb{Z}_2$: $\{0,2\}$ \\ \hline
\end{tabular}
\label{table:tab1}
\end{table*}

Photon transport parameters generally do not exhibit quantization like the electronic Hall conductivity. However, these helical edge states are spin-1 quantized along the direction of propagation, 
\begin{equation}\label{edgespin}
(\sigma_z\otimes \hat{\mathbf{k}}\cdot\mathbf{S})\psi_{\rm QMEE}^\pm=\pm \psi_{\rm QMEE}^\pm,
\end{equation}
with $\hat{\mathbf{k}}=\hat{\mathbf{y}}$ in this case. Equation.~\eqref{edgespin} reveals that the spin projection of each QMEE edge state along the propagation axis has quantized magnitude. This also ensures $\mathbf{P}_\pm =\pm\hat{\mathbf{k}}~u_\pm$, where $\mathbf{P}_\pm$ is the Poynting vector and $u_\pm=\psi^\pm_{\rm QMEE \dagger}\psi_{\rm QMEE}^\pm= \varepsilon|\mathbf{E}_\pm|^2+\mu|\mathbf{H}_\pm|^2$ is the energy density. 

Finally, we emphasize that the QMEE edge states are different from the photonic counterparts of the Jackiw-Rebbi (JR) modes in the electronic context~\cite{Jackiw1976,shen2012topological}. Photonic JR modes do not require nonlocality, and can emerge at a domain wall between two ME media with opposite photon masses, where $m_{\rm ph}(x)$ changes sign across the wall, $m_{\rm ph}(0)=0$. In this case, we find the bound JR states,
\begin{equation}\label{JR}
\psi_\pm^{\mathrm{JR}}(x)=\frac{\psi_0^{\mathrm{JR}}}{\sqrt{2}}\begin{bmatrix}
-\lambda\mathbf{e}_\pm \\
\pm i\mathbf{e}_\mp
\end{bmatrix}\exp{[-\lambda\int^x\mathrm{d}x'm_{ph}(x')]},
\end{equation}
with a same linear dispersion $\omega=\pm vk_y$, where $\lambda=\mathrm{sgn}[m_{\rm ph}(\infty)]=-\mathrm{sgn}[m_{\rm ph}(-\infty)]=\pm1$ is the sign of the photon mass at infinity. The dispersion of the JR modes does not depend on the mass profile $m_{\rm ph}(x)$. However, their mode profiles peak at the domain wall, which violate the open boundary conditions, and extend into both media. As a result, the mode profiles will follow the details of $m_{\rm ph}(x)$ on both sides of the wall~\cite{choi2025topological}. Photonic JR modes therefore require a partner medium with the opposite photon mass, and their mode profiles can be sensitive to the edge conditions. In stark contrast, the QMEE edge states originate from the nonlocal photon mass $m_{\rm ph}(\mathbf{k})$ within the spin-1 topological EM medium, where the ME viscosity enables a solution following the open boundary condition at the edge. Therefore, the QMEE edge states reside entirely inside the ME medium, with the mode profile fixed by the topological bulk parameters and independent of the contacting medium.

\section{Conclusions}\label{sec:Conclusions}
In summary, we have introduced the quantum magneto-electric effects (QMEE), a time-reversal-invariant spin-1 topological electromagnetic phase of 2D media that originates from the nonlocal ME response $\eta(\omega,\mathbf{k})$. We revealed that the spatial dispersion of $\eta(\omega,\mathbf{k})$, i.e., the ME viscosity, introduces a momentum-dependent effective photon mass that regularizes the continuum theory and gives rise to opposite Chern numbers $C_{\pm}=\pm2N$ for the degenerate bulk bands without an artificial momentum cutoff. We further introduced the unique edge signature of this spin-1 topological EM phase, the helical massless spin-1 QMEE edge states with linear dispersion that connect the bulk band gap. Our theory leverages the Dirac-Maxwell correspondence, and we summarize the correspondence between the spin-1 photonic QMEE and spin-1/2 electronic quantum spin Hall phase in Table.~\ref{tab:DiracMaxwell}. Our results establish the QMEE as the $\mathcal{T}$ invariant counterpart of the quantum gyroelectric effect~\cite{van2018quantum}, and reveal nonlocality as a topological degree of freedom of ME materials, paving the way for robust ME devices.

\section*{Acknowledgements} This research was supported by the Office of Naval Research under award number N00014231270.

\bibliography{reference.bib}

\end{document}